%% file: manuscript.tex
\documentclass[pdflatex,sn-mathphys-num]{sn-jnl}
\usepackage[T1]{fontenc}
\usepackage[utf8]{inputenc}
\usepackage{amsmath,amssymb,amsfonts}
\usepackage{graphicx}
\usepackage{booktabs,array}
\usepackage{xurl}
\hypersetup{hypertexnames=false,pdftitle={After the Model Change: Answer History Predicts Brand Mentions in a New Gemini Model Better than Brand Memory},pdfauthor={Dmitrij Żatuchin}}
\makeatletter\@secpenalty=0\makeatother % with ragged bottoms, the default bonus breaks pages early before headings
\begin{document}

\title[After the Model Change]{After the Model Change: Answer History Predicts Brand Mentions in a New Gemini Model Better than Brand Memory}

\author*[1]{\fnm{Dmitrij} \sur{\.Zatuchin}}\email{dmitrij@rankfor.ai}
\affil*[1]{\orgname{Rankfor.AI Sp. z o.o.}, \orgaddress{\city{Wroc\l{}aw}, \country{Poland}}}

\abstract{On 12 November 2026 Google brought Gemini 4 Hydrogen to Google Search for all users. Brand monitoring built on the previous model then needs to know whether the answer history collected so far still says which brands the new model will name. We froze forecasts from 12 Gemini 3.1 Pro answers per brand and question and scored them on Gemini 4 Hydrogen answers collected 2.5 days after the last Pro answer: 54 buyer questions in English, Estonian and Finnish, 12 software brands, 162 answers without search and 162 with search. We compared this history with two brand-level memory scores: a recall probe that asked Hydrogen to list the best-known brands in each category, and a public authority score derived from Hydrogen's recall. Without search, the pooled Pro history scored a Brier score of 0.0489, against 0.0313 for the same kind of forecast on Pro's own answers of 13 November. The arm with search also added a search instruction; there the history scored 0.0587, against 0.0563 for Pro history on a Pro wave with the same instruction. The recall probe scored 0.1986 and 0.2022, the authority score 0.2215 and 0.2216, and a constant 0.5 scores 0.25. History beat both memory scores in both arms, with every paired interval excluding zero, also with any one brand left out. Hydrogen ranked Microsoft Dynamics 365 among the best-known CRM brands and named it in 2\% of answers; it never listed MyCashflow yet named it in 33\% to 50\% of answers about small online shops in Finland and Estonia. Of 197 brand and question cells that Pro named always or never on 13 November, 186 kept that pattern without search and 181 with search; the changes concentrated in e-commerce. Two model adjudicators confirmed all 100 sampled mentions. Per-question answer history survived this model change with a moderate loss of accuracy, and brand memory is a weak substitute for it.}

\keywords{large language models; brand recommendations; model updates; forecasting; parametric memory; generative search}

\maketitle

\section{Introduction}\label{sec:intro}

Companies now track which brands AI assistants name when buyers ask for a product or supplier. Our earlier study showed that, for a fixed model and question, the brands named in past answers predict the brands named later, over intervals from 1.5 hours to 52 days \cite{zatuchin2026forecasting}. That result holds the model fixed. Providers replace models, and a replacement could make the collected history worthless overnight.

On 12 November 2026 Google brought Gemini 4 Hydrogen to Google Search for all users worldwide and called it the biggest model upgrade to Search yet \cite{google2026hydrogen}; DEJAN reports that it became the default model in AI Mode the same day \cite{dejan2026authority}. The next day, DEJAN published an authority ranking of 187,070 brands derived from what Hydrogen recalls when asked to list brands, with search switched off \cite{dejan2026authority}. The two events raise the three research questions of Section~\ref{sec:related}: whether the previous model's answer history still predicts the new model, whether a brand-level memory score predicts it better, and which cells the change moved.

We scored forecasts from each source on new Hydrogen answers. The previous model's history kept predicting the new model's answers far better than either memory score. Without search, its Brier score was 56\% higher than on Pro's own answers of 13 November. The arm with search also added a search instruction absent from the Pro history, and there the Brier score was 4\% higher than that of a nine-answer Pro history on a separate Pro wave with the same instruction. Memory scores fail where the question carries the information: a buyer in Finland asking about small online shops gets different brands than a list of the best-known e-commerce platforms suggests.

\section{Background and research questions}\label{sec:related}

Brand monitoring assumes that answers to a fixed question carry information about later answers. Repeated identical prompts can return different outputs at fixed settings \cite{atil2024nondeterminism}, so audits repeat each question \cite{zatuchin2026dice}, and for a fixed model the brands named in past answers predicted later mentions over intervals from 1.5 hours to 52 days \cite{zatuchin2026forecasting}. Model behaviour can also change between dated versions of one commercial service \cite{chen2023changing}. Whether history collected on one model carries over to its successor is open.

\begin{quote}
\textbf{RQ1.} Does per-question answer history from Gemini 3.1 Pro predict which brands Gemini 4 Hydrogen names for the same questions, and how much accuracy does it lose against Pro's own later answers?
\end{quote}

Knowledge stored in model parameters can be read with prompts \cite{petroni2019lama}, and retrieval adds documents found at answer time \cite{lewis2020rag}. Recall without retrieval is weaker for less popular entities \cite{mallen2023trust}, and a model's accuracy on a fact rises with the number of pretraining documents about it \cite{kandpal2023longtail}. Brand authority maps built from list prompts with search switched off measure this stored recall at brand level \cite{dejan2026authority}. Such a score needs no answer history, which makes it attractive right after a model change, and it carries no information about the market or language of a question.

\begin{quote}
\textbf{RQ2.} Does a brand-level memory score of the new model predict its mentions better than the previous model's answer history?
\end{quote}

Within one model, brand and question cells named in all or none of the earlier answers mostly kept that pattern over seven weeks \cite{zatuchin2026forecasting}. Work on generative engine optimisation shows that changes to source content can change what generated answers show \cite{aggarwal2023geo}, so a monitoring service that sees a mention move needs to know how much movement a model change alone produces.

\begin{quote}
\textbf{RQ3.} Which brand and question cells changed between the two models, and where did the changes concentrate?
\end{quote}

The questions are exploratory. The decision rules of Section~\ref{sec:rules}, fixed before collection, answer RQ1 and RQ2; RQ3 is descriptive. Our earlier work measured brand inclusion and concentration in LLM recommendations across industries and systems \cite{zatuchin2026consideration}, audited brand and source discovery under repeated queries \cite{zatuchin2026discovery}, and showed that the language of a question selects the market in commercial recommendations \cite{zatuchin2026market}.

\section{Study design}\label{sec:design}

\subsection{Questions, brands and target}

The 54 question contexts are those of the earlier study \cite{zatuchin2026forecasting}: nine question families in three software categories (sales CRM, online shop platforms, project management tools), each written in English, Estonian and Finnish and asked for a buyer in Estonia and for a buyer in Finland. Each context is scored against four candidate brands from its category, 12 brands in all: HubSpot, Zoho CRM, Microsoft Dynamics 365 and Insightly; WooCommerce, BigCommerce, MyCashflow and PrestaShop; ClickUp, Smartsheet, ProofHub and Wrike. Each prompt asks which products the model would consider for a small company operating in the stated country and names no brand. The target is a lexical mention: the brand's name or a listed alias appears in the answer as a sequence of word tokens after Unicode normalisation and case folding, whatever the tone of the mention. A human check of the same label rule on 300 sampled pairs from the earlier waves found two disagreements \cite{zatuchin2026forecasting}. On the Hydrogen answers, two language models, Gemini 3.1 Pro and GPT-5.5, each read 100 sampled mentions (34 English, 33 Estonian, 33 Finnish) under one written rubric and confirmed all 100 (Wilson 95\% interval 96.3\% to 100\%); this precision check is model-adjudicated.

\subsection{Collection}

All forecasts were fixed before collection of the answers they predict. They were not externally preregistered.

The 12 brands and 54 question contexts are a purposive frame carried over from the earlier study \cite{zatuchin2026forecasting}: no size-based sampling frame was drawn, and the frame includes one regional platform, the Finnish MyCashflow. The contexts were written for that study and none names a brand; we know of no public set of real buyer queries for these categories in the three languages and two markets. We asked each context three times in each of two arms, with low thinking effort, temperature 1.0, a maximum of 8,192 output tokens and no retries. The arm without search sent no tool. The arm with search enabled the Google Search tool and added the system instruction used in the earlier study's search arm: ``Use Google Search to check current information before you answer.'' Every request named \texttt{gemini-4-hydrogen}, and all 324 responses reported that model version. The study's Python collector sent the requests to the \texttt{generateContent} endpoint of the Gemini API in 20 minutes from 21:40 UTC on 15 November 2026, 2.5 days after the last Pro answer used in the history; it logged times, model versions and token counts, and did not log the client's network location. No answer was empty, truncated or incomplete, so each arm's denominator is 162 answers and 648 brand labels, with 271 mentions without search and 247 with search.

The settings differ from the four Pro history waves in two respects besides the model. The Pro waves enabled the search tool without the instruction, and Pro used it rarely: in 4 of 162 answers on 13 November. The arm without search sent no tool, so it compares Hydrogen without a tool against Pro answers that, with few exceptions, returned no search activity. The arm with search added the instruction, which none of the history waves used; its closest reference is a separate Pro wave of 23 September, outside the four history waves, in which Pro answered with the same instruction \cite{zatuchin2026forecasting}.

\subsection{History predictors}

All history comes from Gemini 3.1 Pro answers to the same contexts in four earlier waves: 22 and 23 September, 22 October and 13 November 2026, three answers per context in each. For brand $b$ and context $q$, let $m$ and $n$ be mention and answer counts.

\begin{itemize}
\item \emph{Pooled rate with $k$ answers}: $\min(\max(m_{bq}/k, 0.05), 0.95)$ over the latest $k$ Pro answers to the context. The primary predictor uses $k = 12$; $k = 6$ and $k = 9$ are secondary.
\item \emph{Brand history}: $(m_b + 20g)/(n_b + 20)$, pooling a brand's labels over its 18 contexts, with $g$ the overall rate.
\item \emph{Overall rate}: $g$ over the same twelve answers per context.
\item \emph{Constant}: 0.5.
\end{itemize}

\subsection{Memory predictors}

Both memory predictors give one probability per brand, the same for every question, language and market.

\emph{Memory A, the recall probe.} Before collecting the study answers, we asked Hydrogen, without a search tool and with the arm settings above, ``Name the 20 best-known \{topic\} brands, one per line, most prominent first. Say nothing else.'' for e-commerce platforms, project management software and sales CRM software, ten times each. A brand on line $i$ scores $(21 - i)/20$ and an absent brand 0; its recall score, between 0 and 1, is the mean over the ten answers. All 30 answers were usable. The score measures how prominently Hydrogen lists a brand among the best-known brands of its category; it carries no information about a buyer's question.

\emph{Memory B, public authority.} The overall authority score (0 to 100) printed on each brand's page of DEJAN's Hydrogen study, read on 15 November 2026 \cite{dejan2026authority}. MyCashflow has no page and receives 0.

Each score is mapped to a probability by a logistic function, clipped to [0.05, 0.95], with intercept and slope fitted by penalised maximum likelihood on the 648 labels of the 13 November Pro wave. Fitting on past labels calibrates memory on data available before the test. A secondary analysis refits memory B without MyCashflow and scores it on the remaining brands.

\subsection{Scoring and decision rules}\label{sec:rules}

The Brier score is the mean squared difference between forecast and outcome, and the log loss the mean negative log probability of the outcome; lower is better. The primary predictor had to beat the constant, the overall rate and brand history on both scores in each arm. History was declared to beat a memory predictor when the paired intervals for both scores excluded zero in its favour, and memory to beat history under the mirror condition. Intervals are 95\% percentiles of 2,000 paired bootstrap resamples of the nine question families, which keep each family's translations, markets, repeats and candidates together. Both scores are strictly proper \cite{brier1950,gneiting2007scoring}; with nine clusters the intervals are approximate \cite{cameron2008bootstrap}.

\section{Results}\label{sec:results}

\subsection{History survived the model change}\label{sec:history}

Table~\ref{tab:scores} gives every frozen predictor in both arms. The twelve-answer pooled Pro rate scored a Brier score of 0.0489 and a log loss of 0.1858 without search, and 0.0587 and 0.2167 with search. It passed its gate in both arms. On the Pro answers of 13 November, the twelve-answer pooled rate had scored 0.0313 \cite{zatuchin2026forecasting}. That forecast pooled twelve earlier Pro answers, the latest from 22 October, and looked 21.6 days ahead; here the pool ends with 13 November and the gap is 2.5 days. Measured against that score, the error without search rose by 56\%. The arm with search changed the instruction as well as the model, so its rise of 87\% against 0.0313 mixes the two changes. Its closest reference is the 0.0563 that the nine-answer pooled Pro rate scored on that separate wave of 23 September, which used the same instruction and began about 2.5 hours after its last history answer. Against it, with a twelve-answer pool and a 2.5-day gap, the error with search was 4\% higher. The nine-answer pool scored 0.0575 on Hydrogen with search (Table~\ref{tab:scores}). Both errors are below the 0.0787 that Pro history achieved on Gemini 3.8 Flash \cite{zatuchin2026forecasting}.

\input{tables/scores.tex}

The three pool sizes scored alike. With search, the nine-answer pool had a slightly lower log loss than the twelve-answer pool (interval $[0.0002, 0.0089]$ for twelve minus nine); every other pool comparison included zero (Table~\ref{tab:intervals}).

\input{tables/intervals.tex}

\subsection{Brand memory predicted poorly}\label{sec:memory}

The recall probe scored 0.1986 without search and 0.2022 with search, and the authority score 0.2215 and 0.2216. Their Brier scores were 6\% to 19\% lower than those of the overall rate (0.2448 and 0.2359) and far above those of brand history (0.1064 and 0.0998), which itself uses no information about the question. History beat both memory predictors in both arms: all eight paired intervals for the memory predictors in Table~\ref{tab:intervals} lie below zero, the one closest to zero being $[-0.1942, -0.0999]$ for the recall probe without search. Restricted to the 11 brands with an authority page, the refitted authority score scored 0.2109 against 0.0448 for history without search (interval $[-0.1973, -0.1315]$), and 0.2000 against 0.0595 with search ($[-0.1723, -0.1049]$).

\input{tables/memory.tex}

\begin{figure}[t]
\centering
\includegraphics[width=\textwidth]{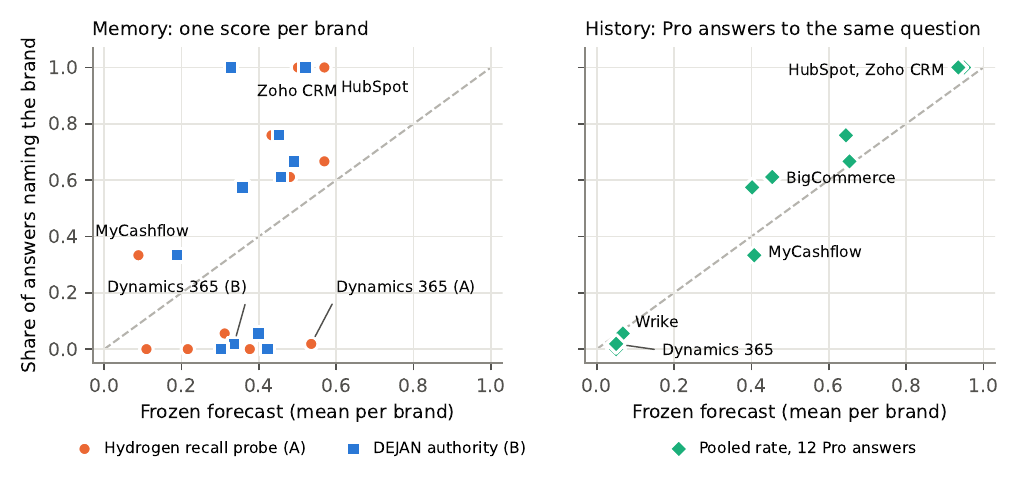}
\caption{Mean frozen forecast per brand against the share of Hydrogen answers without search that named it, 12 brands. The dashed line marks perfect agreement. Left: the two memory predictors, one probability per brand. Right: the twelve-answer pooled Pro rate, averaged over the brand's contexts; the Dynamics 365 marker sits over those of Insightly, ProofHub and Smartsheet, which share its forecast and were named in no answer.}\label{fig:observed}
\end{figure}

Table~\ref{tab:memory} and Figure~\ref{fig:observed} show why. Hydrogen recalled Microsoft Dynamics 365 near the top of its CRM lists (recall score 0.90), above Zoho CRM (0.85), yet it named Dynamics 365 in 2\% of answers without search and none with search, while it named Zoho CRM in 100\% and 96\%. The questions ask for products for a small company operating in Estonia or Finland, and the answers follow the question. MyCashflow, a Finnish platform, never appeared in the recall lists and has no authority page, yet Hydrogen named it in 33\% of answers without search and 50\% with search. In sales CRM, where the answers named the same two brands almost every time, history scored 0.0074 without search and the recall probe 0.1916: Hydrogen listed all four CRM brands in every probe answer, and its answers to the buyer questions named two of them.

\input{tables/transitions.tex}

\subsection{What the model change moved}\label{sec:change}

Table~\ref{tab:transitions} compares the cells' three Hydrogen answers with their three Pro answers of 13 November. Of 197 cells that Pro named in all or none of its answers, 186 kept that pattern without search and 181 with search, against 190 of 201 between the last two Pro waves. The model change produced full flips, which no Pro-to-Pro interval had shown: four without search and two with search, all in e-commerce questions. Without search, PrestaShop appeared in two questions about Finland where Pro had not named it on 13 November; across all 12 Pro answers it had named PrestaShop in none for one question and in 3 for the other. BigCommerce appeared in a Finnish question about Estonia (0 of 12 Pro answers), and MyCashflow disappeared from an Estonian question about Finland (9 of 12). With search, WooCommerce appeared in a Finnish question about Estonia (0 of 12) and BigCommerce disappeared from a Finnish question about Finland (11 of 12). Across the 183 cells that Pro named always or never in all twelve answers, 175 held without search and 173 with search.

The movement concentrated in e-commerce brands that Pro had already named only some of the time. Without search, BigCommerce rose from 44\% of its candidate labels on 13 November to 61\%, and PrestaShop from 37\% to 57\%; with search, BigCommerce fell to 22\%. History scored 0.1130 on e-commerce without search and 0.1350 with search, its weakest category. HubSpot stayed at 100\%, and the four brands Pro never named stayed at or near zero.

\subsection{Sensitivity to the brand set}\label{sec:lobo}

We repeated the scoring 12 times per arm, each time leaving one brand out and keeping the frozen forecasts. The pooled Pro rate scored 0.0368 to 0.0531 without search and 0.0405 to 0.0638 with search; the recall probe 0.1824 to 0.2195 and the authority score 0.2006 to 0.2334 across both arms. In all 24 subsets the paired intervals for both memory scores stayed below zero for the Brier score and the log loss. The rise without search against Pro's own answers depends more on the brand set: it ranged from 27\% without BigCommerce to 90\% without ClickUp, around the 56\% of the full set.

\subsection{Search behaviour}\label{sec:search}

With the search tool and the instruction, 160 of 162 Hydrogen answers returned search activity, with 885 search queries in all. Pro with the same instruction had returned search activity in 100 of 162 answers on 23 September \cite{zatuchin2026forecasting}. No answer in the arm without a tool returned search activity. The history error with search (0.0587) was higher than without (0.0489), and search moved some brands in opposite directions to the change without search, BigCommerce most of all.

\section{Discussion}\label{sec:discussion}

A model change can break a monitoring baseline; this one did not. Forecasts from the previous model's answers lost some accuracy and still scored far better than brand history, the overall rate or any memory score (RQ1, RQ2). Single cells can still flip: of the six full flips, three came from cells that Pro had named in all or none of its twelve answers, and all six fell in e-commerce questions (RQ3).

For monitoring practice we propose a diagnostic to run after a model change: score the forecasts from the previous model's history on a fresh wave of the new model, compare the error with the previous model's own error at a similar gap, and list the settled cells that flipped before reporting any brand-level change. This workflow follows from the results; the study did not test it, and consumer effects, causal mechanisms and commercial returns were not measured.

Brand memory measures something real: which brands a model knows and connects. It predicts poorly which brands a model names for a particular buyer. Brand-level scores, which ignore the question's market and language, predicted worse than the history of answers to the same question. Memory scores therefore describe a model's knowledge of a brand, and answer history describes its behaviour on the questions a buyer asks. For forecasting mentions on a buyer's question, the second is the relevant input.

\subsection{Limitations}

The study covers one model change, measured once, 2.5 days after the last Pro answer, with 54 question contexts, 12 software brands, three categories and two markets. The brands and questions are a purposive frame, and the size of the error rise depends on which brands are in it (Section~\ref{sec:lobo}). Further model changes, longer intervals after a change, other providers, other categories and a size-based brand frame would show how general the result is.

The answers come from the provider's API. AI Mode and other consumer interfaces may differ in configuration, and their behaviour needs separate measurement. The arm without search sent no tool, while the earlier Pro waves had the tool available and used it rarely; the comparison carries that small difference. The arm with search added an instruction that the history waves lacked, and Hydrogen searched in 160 of its 162 answers; its comparison with Pro history mixes the model change with that change of instruction.

Both memory predictors are brand-level scores mapped to probabilities on earlier labels. The authority score is DEJAN's public overall score; its per-industry scores and full data were not used. A memory score conditioned on the question's market and language would need its own test. The outcome is lexical brand presence, including incidental and negative mentions, and the intervals rest on nine question families. On the Hydrogen answers, two model adjudicators checked the precision of 100 mentions; recall rests on the human check of the same rule on the earlier Pro waves.

\section{Conclusion}\label{sec:conclusion}

After Google moved Search to Gemini 4 Hydrogen, forecasts frozen from Gemini 3.1 Pro answers still predicted which of 12 brands the new model named for 54 buyer questions, with a Brier score of 0.0489 without search and 0.0587 with search. Two brand-level memory scores, our recall probe and a public authority score, scored 0.1986 to 0.2216, nearer to the 0.25 of a constant 0.5 than to answer history. Across this model change, per-question answer history remained a far better basis for brand mention forecasts than brand memory.

\section*{Declarations}

\textbf{Data availability.} Question texts, labels, frozen forecasts, memory inputs, aggregate results and the label-validation summary for this study are on Zenodo at \url{https://doi.org/10.5281/zenodo.24817522}; supporting data for the earlier waves are at \url{https://doi.org/10.5281/zenodo.24249785}. Raw model answers are not released.

\textbf{Competing interests.} The author founded Rankfor.AI, which sells AI visibility measurement.

\textbf{Funding.} This work was funded by Rankfor.AI Sp. z o.o.

\textbf{Use of AI tools.} The author used Anthropic Claude to support data collection and processing and manuscript preparation, including language and logical-structure checks. The author takes responsibility for the research, interpretation and final manuscript. Gemini models were the object of study.

\bibliography{references}

\end{document}

%% file: tables/scores.tex
\begin{table}[t]
\small
\caption{Frozen forecasts scored on Gemini 4 Hydrogen answers to the 54 questions, 648 brand labels per arm. History predictors use the Gemini 3.1 Pro answers of four earlier waves; the memory predictors use one score per brand. Lower is better. The primary predictor is in bold.}\label{tab:scores}
\setlength{\tabcolsep}{3pt}
\begin{tabular*}{\textwidth}{@{\extracolsep\fill}lrrrr}
\toprule
 & \multicolumn{2}{c}{Without search} & \multicolumn{2}{c}{With search} \\
Predictor & Brier & Log loss & Brier & Log loss \\
\midrule
Constant 0.5 & 0.2500 & 0.6931 & 0.2500 & 0.6931 \\
Overall Pro rate & 0.2448 & 0.6828 & 0.2359 & 0.6646 \\
DEJAN authority (memory B) & 0.2215 & 0.6357 & 0.2216 & 0.6385 \\
Hydrogen recall probe (memory A) & 0.1986 & 0.5866 & 0.2022 & 0.6029 \\
Brand history & 0.1064 & 0.3242 & 0.0998 & 0.3061 \\
Pooled rate, 6 Pro answers & 0.0497 & 0.1871 & 0.0563 & 0.2135 \\
Pooled rate, 9 Pro answers & 0.0492 & 0.1861 & 0.0575 & 0.2120 \\
\textbf{Pooled rate, 12 Pro answers} & 0.0489 & 0.1858 & 0.0587 & 0.2167 \\
\botrule
\end{tabular*}
\end{table}

%% file: tables/intervals.tex
\begin{table}[t]
\footnotesize
\caption{Paired differences, twelve-answer pooled rate minus the comparator, with 95\% percentile intervals from 2,000 resamples of the nine question families. An interval below zero favours the Pro history.}\label{tab:intervals}
\setlength{\tabcolsep}{1.5pt}
\begin{tabular*}{\textwidth}{@{\extracolsep\fill}lllll}
\toprule
 & \multicolumn{2}{c}{Without search} & \multicolumn{2}{c}{With search} \\
Comparator & Brier & Log loss & Brier & Log loss \\
\midrule
Recall probe (A) & [$-$0.1942, $-$0.0999] & [$-$0.5244, $-$0.2557] & [$-$0.1718, $-$0.1142] & [$-$0.4609, $-$0.3074] \\
DEJAN authority (B) & [$-$0.2070, $-$0.1284] & [$-$0.5472, $-$0.3175] & [$-$0.1887, $-$0.1355] & [$-$0.4967, $-$0.3334] \\
Brand history & [$-$0.1188, $-$0.0094] & [$-$0.2984, $-$0.0113] & [$-$0.0804, $-$0.0080] & [$-$0.1892, $-$0.0037] \\
Overall Pro rate & [$-$0.2364, $-$0.1523] & [$-$0.6035, $-$0.3693] & [$-$0.2176, $-$0.1376] & [$-$0.5543, $-$0.3385] \\
Constant 0.5 & [$-$0.2371, $-$0.1463] & [$-$0.6085, $-$0.3524] & [$-$0.2280, $-$0.1450] & [$-$0.5812, $-$0.3441] \\
Pooled rate, 9 answers & [$-$0.0010, 0.0003] & [$-$0.0024, 0.0015] & [$-$0.0001, 0.0026] & [0.0002, 0.0089] \\
Pooled rate, 6 answers & [$-$0.0053, 0.0052] & [$-$0.0135, 0.0149] & [$-$0.0002, 0.0055] & [$-$0.0015, 0.0075] \\
\botrule
\end{tabular*}
\end{table}

%% file: tables/memory.tex
\begin{table}[t]
\footnotesize
\caption{The two memory scores beside observed mention rates. Recall: mean position weight over ten probe answers per category (1 for first place, 0 if absent). DEJAN: overall authority from its public page; MyCashflow has none. Each score maps to one probability per brand (memory A and B), fitted on the earlier Pro labels. Named: share of the brand's 54 candidate labels in which it was mentioned, for Pro on 13 November and for Hydrogen without and with search.}\label{tab:memory}
\setlength{\tabcolsep}{2.5pt}
\begin{tabular*}{\textwidth}{@{\extracolsep\fill}lrrrrrrr}
\toprule
 & \multicolumn{2}{c}{Recall probe} & \multicolumn{2}{c}{DEJAN} & \multicolumn{3}{c}{Named} \\
Brand & Score & Memory A & Authority & Memory B & Pro & Hydrogen & + search \\
\midrule
HubSpot & 0.95 & 0.57 & 50.1 & 0.52 & 100\% & 100\% & 100\% \\
WooCommerce & 0.95 & 0.57 & 46.2 & 0.49 & 70\% & 67\% & 78\% \\
Microsoft Dynamics 365 & 0.90 & 0.54 & 25.3 & 0.34 & 0\% & 2\% & 0\% \\
Zoho CRM & 0.85 & 0.50 & 24.2 & 0.33 & 98\% & 100\% & 96\% \\
BigCommerce & 0.82 & 0.48 & 41.9 & 0.46 & 44\% & 61\% & 22\% \\
ClickUp & 0.75 & 0.43 & 41.2 & 0.45 & 59\% & 76\% & 65\% \\
Smartsheet & 0.67 & 0.38 & 37.3 & 0.42 & 0\% & 0\% & 0\% \\
PrestaShop & 0.65 & 0.37 & 28.4 & 0.36 & 37\% & 57\% & 46\% \\
Wrike & 0.56 & 0.31 & 34.1 & 0.40 & 2\% & 6\% & 0\% \\
Insightly & 0.38 & 0.22 & 20.5 & 0.30 & 0\% & 0\% & 0\% \\
ProofHub & 0.09 & 0.11 & 20.3 & 0.30 & 0\% & 0\% & 0\% \\
MyCashflow & 0.00 & 0.09 & none & 0.19 & 44\% & 33\% & 50\% \\
\botrule
\end{tabular*}
\end{table}

%% file: tables/transitions.tex
\begin{table}[t]
\small
\caption{Stability of the 216 brand and question cells. Settled: the brand was named in all three or none of the earlier wave's answers. Moved: a settled cell changed by one or two answers. Flipped: always became never, or the reverse. Mixed after: cells whose three later answers disagreed. The first row is the last Pro-to-Pro interval, for reference.}\label{tab:transitions}
\setlength{\tabcolsep}{3pt}
\begin{tabular*}{\textwidth}{@{\extracolsep\fill}lrrrrr}
\toprule
Interval & Settled before & Unchanged & Moved & Flipped & Mixed after \\
\midrule
Pro to Pro, 22 Oct to 13 Nov & 201 & 190 & 11 & 0 & 19 of 216 \\
Pro to Hydrogen, without search & 197 & 186 & 7 & 4 & 13 of 216 \\
Pro to Hydrogen, with search & 197 & 181 & 14 & 2 & 23 of 216 \\
\botrule
\end{tabular*}
\end{table}